\documentclass[floatfix,aps,amsmath,nofootinbib,twocolumn,10pt]{revtex4}

\usepackage{listings}
\usepackage{graphicx}
\usepackage{bm}
\usepackage{rotating}
\usepackage{array}
\usepackage{amsmath}
\usepackage{amssymb} 
\usepackage{mathrsfs} 
\usepackage{cancel}
\usepackage{subfig}
\usepackage{float}
\usepackage{caption}
\usepackage{xcolor}

\def\({\left(}
\def\){\right)}
\def\[{\left[}
\def\]{\right]}

\def\e{\begin{equation}}
\def\q{\end{equation}}
\def\m{\begin{eqnarray}}
\def\n{\end{eqnarray}}

\begin{document}
\title{Supermassive Black Hole--Fuzzy Dark Matter Soliton Binary System}
\author{Ke Wang$^{1}$}
\affiliation{$^1$Department of Physics, Liaoning Normal University, Dalian 116029, China}

\date{\today}

\begin{abstract}
Fuzzy dark matter (FDM) solitons, as the only stable solution of the Schrödinger-Poisson (SP) equations, are a kind of diffuse and extended astrophysical object. By incorporating the evolution of supermassive black hole (SMBH) into the SP system, this SP system extension can be used to study the SMBH--FDM soliton binary system. In this paper, we simulate the evolution of an equal-mass SMBH--FDM soliton binary system using a pseudospectral algorithm within a modified $\mathtt{PyUltraLight}$. We find that both SMBH and FDM soliton peak well follow the Keplerian orbit when SMBH merely grazes the soliton, while SMBH can ``peel the onion" of the FDM soliton and eventually disrupt the soliton when SMBH's orbit penetrates sufficiently deep inside the soliton. For comparison with future observations, we also compute gravitational waves (GWs) throughout the binary evolution.
\end{abstract} 

\maketitle


\section{Introduction}
\label{sec:intro}
Fuzzy dark matter (FDM)~\cite{Hu:2000ke} is one of the promising candidates for DM~\cite{Rubin:1982kyu,Davis:1985rj,Clowe:2006eq}. As an ultralight spin‑$0$ scalar field with an extraordinarily light mass between $10^{-23}\rm{eV}/c^2$ and $10^{-20}\rm{eV}/c^2$ and a de Broglie wavelength comparable to several kiloparsecs, FDM not only behaves similarly to cold DM on scales larger than its de Broglie wavelength but also alleviates the discrepancies between CDM predictions and observations on sub-galactic scales by smoothing out the inhomogeneities on scales smaller than its de Broglie wavelength and suppressing the formation of excessive sub-galactic structures.
Furthermore, in the self-gravitating FDM systems, a stable ground-state configuration with a size smaller than FDM's de Broglie wavelength can condense within FDM halos, according to the coupled Schrödinger–Poisson (SP) system of equations. This equilibrium configuration is known as an FDM soliton~\cite{Guzman:2004wj}.
While the stable spherical solution of the SP equations (or FDM soliton) can be obtained straightforwardly by the shooting method~\cite{Guzman:2004wj,Davies:2019wgi,Tan:2024dne}, the stable cylindrically symmetric configuration under a non-spherical baryon background can be obtained by the successive over-relaxation method~\cite{Bar:2019bqz,Wang:2025btv}.
As for the more complicated evolution of FDM solitons, such as perturbation, interference/collision and tidal disruption/deformation~\cite{Guzman:2004wj,Paredes:2015wga,Edwards:2018ccc,Bernal:2006ci,Munive-Villa:2022nsr,Koo:2025qac,Schwabe:2016rze,Tan:2024spp}, numerical simulations of the SP equations should be considered.

On the other hand, due to its extended density profile, an FDM soliton can serve as an FDM background and affect the evolution of other systems immersed within it. For example, within an FDM soliton, supermassive black holes (SMBHs) with masses $\lesssim 10\%$ of the soliton mass have ``stone skipping" trajectories~\cite{Wang:2021udl,Zhang:2026mse} and SMBH binaries, with each component also having a mass $\lesssim 10\%$ of the soliton mass, exhibit more rapid merger dynamics than those predicted by semi-analytic approximations~\cite{Boey:2025qbo}. Moreover, gravitational waves propagating through the core or tail of an FDM soliton can be gravitationally lensed~\cite{Wang:2025yom} or undergo frequency modulation~\cite{Wang:2023phr}.

What about the interactions between an FDM soliton and other systems or objects with masses comparable to the soliton? An example is the equal-mass SMBH--FDM soliton binary that may form during galaxy mergers: the SMBH supplies a substantial time-dependent external potential to the soliton, while the soliton can drag the SMBH away from its Keplerian orbit. Such mutual back-reaction can only be addressed by incorporating the dynamical evolution of the SMBH into the SP system and solving this extended SP system numerically. In this paper, we will evolve the SMBH trajectory using the velocity-Verlet scheme and the FDM soliton via the split-step Fourier method within a modified $\mathtt{PyUltraLight}$~\cite{Edwards:2018ccc}. Since the point-like SMBH is generally off-grid during evolution but the FDM soliton is a scalar field defined on the grids, for consistency, we will still solve the Poisson equation to obtain SMBH potential. For details, see Section~\ref{sec:evolution}.

The evolution of a gravitationally bound supermassive equal-mass binary naturally emits GWs, which can be used to probe the properties of the binary components via future detections. 
Therefore, in addition to incorporating SMBH evolution into the SP system, we also take the wave equation for GWs into consideration, while the GW back-reaction on the SMBH--FDM soliton binary is neglected. Here, two assumptions are adopted: 1) the linearized theory holds so that we can directly compute GWs from the energy-momentum tensor of the SMBH--FDM soliton binary; 2) the energy carried away by GWs is at least several orders of magnitude smaller than the dynamical fluctuations (not numerical noise) of individual energy components of the SMBH--FDM soliton binary over one orbital period; otherwise, GWs would contribute to the binary evolution. 
That is to say, computing the GWs emitted during binary evolution not only prepares for future observations, but also serves as an indirect validation of our simulations.

This paper is organized as follows.
In Section~\ref{sec:initialization}, we construct the initial setup for the SMBH--FDM soliton binary.
In Section~\ref{sec:evolution}, we present our numerical simulations of the evolution of an equal-mass SMBH--FDM soliton binary using a modified $\mathtt{PyUltraLight}$~\cite{Edwards:2018ccc}.
In Section~\ref{sec:gw}, we compute the waveforms of GWs emitted during binary evolution.
Finally, a brief summary and discussion are included in Section~\ref{sec:sd}.

\section{Initialization of SMBH--FDM Soliton Binary}
\label{sec:initialization}
For the SMBH--FDM soliton binary, its evolution is governed by the extended SP equations 
\begin{equation}
\label{eq:sp0} 
\begin{cases}
\begin{aligned}
&i\hbar\frac{\partial \Psi(\mathbf{x},t)}{\partial t}=\left(-\frac{\hbar^2}{2m}\nabla^2+m\Phi_{\rm total}(\mathbf{x},t)\right)\Psi(\mathbf{x},t), \\
&\nabla^2 \Phi_{\rm sol}(\mathbf{x},t)=4\pi G m|\Psi(\mathbf{x},t)|^2, \\
&\Phi_{\rm total}(\mathbf{x},t)=\Phi_{\rm sol}(\mathbf{x},t)+\Phi_{\rm BH}(\mathbf{x},t)
\end{aligned}
\end{cases}
\end{equation}
where the FDM field is represented by the complex wavefunction $\Psi$, $m$ is the mass of FDM particles, the gravitational potential $\Phi_{\rm sol}$ is sourced by the FDM mass density $\rho_{\rm sol}=m|\Psi|^2$, $|\Psi|^2$ can be interpreted as the FDM particle number density, the gravitational potential $\Phi_{\rm BH}$ depends on the SMBH mass $M_{\rm BH}$ and its trajectory $\mathbf{x}_{\rm BH}(t)$, and $\mathbf{x}_{\rm BH}(t)$ in turn is determined by $\Phi_{\rm sol}$. 

The above extended SP equations in dimensionless form can be solved numerically.
Therefore, we introduce the length, time, and mass scales as follows 
\begin{align}
\label{eq:unit}
\nonumber
&\mathcal{L}\equiv\frac{\hbar}{mc}\approx6.39\times 10^{-5}\left(\frac{10^{-22}\rm{eV}/c^2}{m}\right)\rm{kpc},\\\nonumber
&\mathcal{T}\equiv\frac{\hbar}{mc^2}\approx6.57\times 10^{6}\left(\frac{10^{-22}\rm{eV}/c^2}{m}\right)\rm{s},\\
&\mathcal{M}\equiv\frac{\hbar c}{Gm}\approx1.34\times 10^{12}\left(\frac{10^{-22}\rm{eV}/c^2}{m}\right)\rm{M}_{\odot}.
\end{align}
With these three base scales, we can define a number of dimensionless variables including spatial position, velocity, wavefunction, density, gravitational potential, mass, time, and energy, respectively 
\begin{align}
\nonumber
\tilde{\mathbf{x}}=\frac{\mathbf{x}}{\mathcal{L}}&,~~~\tilde{\mathbf{x}}_{\rm BH}=\frac{\mathbf{x}_{\rm BH}}{\mathcal{L}},\\\nonumber
\tilde{\mathbf{v}}=\frac{\mathbf{v}}{\mathcal{L}\mathcal{T}^{-1}}&,~~~\tilde{\mathbf{v}}_{\rm BH}=\frac{\mathbf{v}_{\rm BH}}{\mathcal{L}\mathcal{T}^{-1}},\\\nonumber
\tilde{\Psi}=\mathcal{T}\sqrt{mG}\Psi&,~~~\tilde{\rho}_{\rm sol}=\frac{\rho_{\rm sol}}{\mathcal{ML}^{-3}}=|\tilde{\Psi}|^2,\\\nonumber
\tilde{\Phi}_{\rm sol}=\frac{m\mathcal{T}}{\hbar}\Phi_{\rm sol}&,~~~\tilde{\Phi}_{\rm BH}=\frac{m\mathcal{T}}{\hbar}\Phi_{\rm BH},\\\nonumber
\tilde{M}_{\rm sol}=\frac{M_{\rm sol}}{\mathcal{M}}=\int d^3\tilde{x}|\tilde{\Psi}|^2&,~~~\tilde{M}_{\rm BH}=\frac{M_{\rm BH}}{\mathcal{M}},\\
\tilde{t}=\frac{t}{\mathcal{T}}&,~~~\tilde{E}=\frac{E}{\mathcal{ML}^{2}\mathcal{T}^{-2}}.
\end{align}
For the binary, the total energy $\tilde{E}_{\rm total}$ consists of four components
\begin{align}
\label{eq:etot} 
\nonumber
\tilde{E}_{\rm total}=&\frac{1}{2}\tilde{M}_{\rm BH}\tilde{\mathbf{v}}_{\rm BH}^2+\\
&\int d^{3}\tilde{x}\left(\frac{1}{2}\tilde{\Phi}_{\rm sol}|\tilde{\Psi}|^{2}-\frac{1}{2}\tilde{\Psi}^{*}\nabla^{2}\tilde{\Psi}+\tilde{\Phi}_{\rm BH}|\tilde{\Psi}|^{2}\right),   
\end{align}
where the first term is the kinetic energy of SMBH, $\tilde{E}_{\rm k,BH}$; the first term inside the integral is the self‑gravitational potential energy of FDM soliton, $\tilde{E}_{\rm p,self}$; the second term inside the integral is the kinetic energy of FDM soliton, $\tilde{E}_{\rm k,sol}$; and the final term is the interaction potential energy between SMBH and FDM soliton, $\tilde{E}_{\rm p,cross}$.

Replacing the dimensionful variables with dimensionless variables in Eq.~(\ref{eq:sp0}), we get its dimensionless version 
\begin{equation}
\label{eq:sp1} 
\begin{cases}
\begin{aligned}
&i\frac{\partial \tilde{\Psi}(\tilde{\mathbf{x}},\tilde{t})}{\partial \tilde{t}}=\left(-\frac{1}{2}\tilde{\nabla}^2+\tilde{\Phi}_{\rm total}(\tilde{\mathbf{x}},\tilde{t})\right)\tilde{\Psi}(\tilde{\mathbf{x}},\tilde{t}), \\
&\tilde{\nabla}^2 \tilde{\Phi}_{\rm sol}(\tilde{\mathbf{x}},\tilde{t})=4\pi |\tilde{\Psi}(\tilde{\mathbf{x}},\tilde{t})|^2, \\
&\tilde{\Phi}_{\rm total}(\tilde{\mathbf{x}},\tilde{t})=\tilde{\Phi}_{\rm sol}(\tilde{\mathbf{x}},\tilde{t})+\tilde{\Phi}_{\rm BH}(\tilde{\mathbf{x}},\tilde{t}).
\end{aligned}
\end{cases}
\end{equation}
The initial configuration of FDM soliton should be the spherically symmetric solution when SMBH is initially sufficiently far away so that $\tilde{\Phi}_{\rm BH}$ is negligible. Under the ansatz $\tilde{\Psi}(\tilde{r},\tilde{t})=e^{i\tilde{\gamma} \tilde{t}}\tilde{\psi}(\tilde{r})$, the shooting method for the SP system without an external potential yields a soliton mass $\tilde{M}_{\rm sol}=3.88$ and an energy eigenvalue $\tilde{\gamma}=2.45$~\cite{Tan:2024spp}.
Compared with the prediction for $M_{\rm sol}$ from the soliton-halo mass relation~\cite{Schive:2014hza}, for a given halo mass $M_{\rm{halo}}$,
\begin{align} 
\label{eq:halo0}
\nonumber
M_{\rm sol} &\approx 1.25\times 10^{9}\left(\frac{M_{\rm{halo}}}{10^{12}\rm{M}_{\odot}}\right)^{1/3} \left(\frac{m}{10^{-22}{\rm{eV}}/c^2}\right)^{-1}\rm{M}_{\odot}\\
&\approx 9.33\times 10^{-4}\left(\frac{M_{\rm{halo}}}{10^{12}\rm{M}_{\odot}}\right)^{1/3}\mathcal{M},
\end{align}
the initial soliton with scaling symmetry must be rescaled by
\begin{equation}
\label{eq:halo1}
\lambda\approx5.78\times10^{-8}\left(\frac{M_{\rm{halo}}}{10^{12}\rm{M}_{\odot}}\right)^{2/3}.
\end{equation}
Our following simulations are performed with a halo mass $M_{\rm{halo}}=10^{12}\rm{M}_{\odot}$.
Alternatively, the initial configuration of FDM soliton can also be supplied by a fitting formula~\cite{Schive:2014dra}.

From now on, we drop the tildes for notational convenience until Section~\ref{sec:gw}.
Consequently, the initial FDM wavefunction is
\begin{align}
\nonumber
\Psi(\mathbf{x},t_0)=&\lambda\psi(\sqrt{\lambda}|\mathbf{x}-\mathbf{x}_{0,\rm sol}-\mathbf{v}_{0,\rm sol}t_0|)~\times\\
&e^{i(\lambda\gamma t_0+\mathbf{v}_{0,\rm sol}\cdot(\mathbf{x}-\mathbf{x}_{0,\rm sol})-\frac{1}{2}|\mathbf{v}_{0,\rm sol}|^{2}t_0+\delta)},
\end{align}
where $\mathbf{x}_{0,\rm sol}$ is the initial central position of the FDM soliton, $\mathbf{v}_{0,\rm sol}$ is its velocity, $\delta=0$ is the initial phase, and $t_0$ denotes the start time. Given $M_{\rm{sol}}=M_{\rm{BH}}=9.33\times 10^{-4}$ (or $\lambda=5.78\times10^{-8}$), the simulation resolution $N^3=768^3$, and the simulation box length $l=768\times720$, we simulate the dynamics of equal-mass SMBH--FDM soliton binary from $t_0=0$ to $t=2\times10^9$. In Tab.~\ref{tb:set}, we list the setups for $3$ binaries, namely B$1$, B$2$ and B$3$.
\begin{table}[htbp] 
\renewcommand\arraystretch{1.5}
\captionsetup{justification=raggedright}
\caption{Setups for three equal-mass SMBH--FDM soliton binaries, with $M_{\rm{sol}}=M_{\rm{BH}}=9.33\times 10^{-4}$ and initial separation $20480$. For such a two-body point-mass system, an initial velocity of $\pm 0.00015$ yields the circular Keplerian orbit, $\pm 0.00017$ yields an outer elliptical orbit, and $\pm 0.00014$ yields an inner elliptical orbit.} 
\label{tb:set}
\begin{tabular}{ |c | c  c  c | } 
\hline 
Binary & B$1$ & B$2$ & B$3$\\ 
\hline 
$\mathbf{x}_{0,\rm sol}$ & $\left(10240,0,0\right)$ & $\left(10240,0,0\right)$ & $\left(10240,0,0\right)$\\
$\mathbf{x}_{0,\rm BH}$ & $\left(-10240,0,0\right)$ & $\left(-10240,0,0\right)$ & $\left(-10240,0,0\right)$\\
$\mathbf{v}_{0,\rm sol}$ & $\left(0,-0.00017,0\right)$ & $\left(0,-0.00015,0\right)$ & $\left(0,-0.00014,0\right)$\\
$\mathbf{v}_{0,\rm BH}$ & $\left(0,0.00017,0\right)$ & $\left(0, 0.00015,0\right)$ & $\left(0, 0.00014,0\right)$\\
\hline
\end{tabular}
\end{table}

\section{Evolution of SMBH--FDM Soliton Binary}
\label{sec:evolution}
In this paper, we numerically simulate the evolution of equal-mass SMBH--FDM soliton binaries using a modified $\mathtt{PyUltraLight}$~\cite{Edwards:2018ccc}. $\mathtt{PyUltraLight}$ is designed to solve the SP system in a cubic domain under periodic boundary conditions. Then, Eq.~(\ref{eq:sp1}) should be rewritten as 
\begin{equation}
\label{eq:sp2} 
\begin{cases}
\begin{aligned}
&i\frac{\partial \Psi(\mathbf{x},t)}{\partial t}=\left(-\frac{1}{2}\nabla^2+\Phi_{\rm total}(\mathbf{x},t)\right)\Psi(\mathbf{x},t), \\
&\nabla^2 \Phi_{\rm sol}(\mathbf{x},t)=4\pi (|\Psi(\mathbf{x},t)|^2-\langle|\Psi(\mathbf{x},t)|^2\rangle), \\
&\Phi_{\rm total}(\mathbf{x},t)=\Phi_{\rm sol}(\mathbf{x},t)+\Phi_{\rm BH}(\mathbf{x},t),
\end{aligned}
\end{cases}
\end{equation}
where $\langle|\Psi(\mathbf{x},t)|^2\rangle$ is the box-averaged density over the simulation domain. After a sufficiently small timestep $\Delta t$, our modified $\mathtt{PyUltraLight}$ evolves $\Psi(\mathbf{x}, t)$ and $\Phi_{\rm BH,sol}(\mathbf{x}, t)$ as
\begin{equation}
\label{eq:sp3}
\begin{cases}
\begin{aligned}
\dot{\mathbf{x}}_{\rm BH}(t+\Delta t/2)&=\dot{\mathbf{x}}_{\rm BH}(t)+\frac{\ddot{\mathbf{x}}_{\rm BH}(t)\Delta t}{2},\\
\mathbf{x}_{\rm BH}(t+\Delta t)&=\mathbf{x}_{\rm BH}(t)+\dot{\mathbf{x}}_{\rm BH}(t+\Delta t/2)\Delta t,\\
\Phi_{\rm BH}(\mathbf{x},t+\Delta t)&=\mathcal{F}^{-1}\left(-\frac{1}{k^2}\right)\\
&\times\mathcal{F}\frac{4\pi M_{\rm BH}W\left(\mathbf{x}-\mathbf{x}_{\rm BH}(t+\Delta t)\right)}{\Delta x^3},\\
\Psi(\mathbf{x},t+\Delta t/2) &= \mathcal{F}^{-1}\exp\left[-\frac{i\Delta t}{2}k^{2}\right]\\
&\times\mathcal{F}\exp\left[-\frac{i\Delta t}{2}\Phi_{\rm total}(\mathbf{x},t)\right] \Psi(\mathbf{x},t),\\
\Phi_{\rm sol}(\mathbf{x},t+\Delta t)&=\mathcal{F}^{-1}\left(-\frac{1}{k^2}\right)\mathcal{F}\,4\pi|\Psi(\mathbf{x},t+\Delta t/2)|^2,\\
\Phi_{\rm total}(\mathbf{x},t+\Delta t) &=\Phi_{\rm sol}(\mathbf{x},t+\Delta t)+\Phi_{\rm BH}(\mathbf{x},t+\Delta t),\\
\Psi(\mathbf{x},t+\Delta t) = \exp&\left[-\frac{i\Delta t}{2}\Phi_{\rm total}(\mathbf{x},t+\Delta t)\right] \Psi(\mathbf{x},t+\Delta t/2),\\
\ddot{\mathbf{x}}_{\rm BH}(t+\Delta t)&=-\mathcal{F}^{-1}(ik)\mathcal{F} \Phi_{\rm sol}\left(\mathbf{x}_{\rm BH}(t+\Delta t),t+\Delta t\right),\\
\dot{\mathbf{x}}_{\rm BH}(t+\Delta t)&=\dot{\mathbf{x}}_{\rm BH}(t+\Delta t/2)+\frac{\ddot{\mathbf{x}}_{\rm BH}(t+\Delta t)\Delta t}{2},
\end{aligned}
\end{cases}
\end{equation}
where top dots denote derivatives with respect to $t$, $\Delta x$ denotes the uniform grid‑cell size of the simulation domain, $k$ is the wavenumber in the Fourier domain, all equations follow the computational execution order from top to bottom, $\mathcal{F}$ and $\mathcal{F}^{-1}$ denote the discrete Fourier transform and its inverse respectively, the order of these operations runs from right to left, and 
the global average density components for both BH and soliton are removed during each Poisson solve.

Here, SMBH trajectory is updated by the velocity‑Verlet scheme and soliton scalar field is evolved by the split‑step Fourier method. 
Both the gradient operator $\nabla$ and the Laplacian operator $\nabla^2$ are deal with the spectral method. Similarly to $\Phi_{\rm sol}(\mathbf{x},t+\Delta t)$, for consistency\footnote{Due to periodic boundary conditions, there are images of soliton and SMBH. $\Phi_{\rm sol}(\mathbf{x},t+\Delta t)$ from Poisson solve, in fact, includes the contribution of all soliton images. However, $\Phi_{\rm BH}(\mathbf{x},t+\Delta t)=-M_{\rm BH}/|\mathbf{x}-\mathbf{x}_{\rm BH}(t+\Delta t)|$ does not take SMBH images into consideration. Therefore, for consistency, both of them are given by Poisson solve. Finally, we suppress the effects of images by enlarging the ratio of the length of simulation box to the size of binary system to $l/|\mathbf{x}_{\rm sol}-\mathbf{x}_{\rm BH}|\sim27$.}, $\Phi_{\rm BH}(\mathbf{x},t+\Delta t)$ is also given by Poisson solve, instead of using $-M_{\rm BH}/|\mathbf{x}-\mathbf{x}_{\rm BH}(t+\Delta t)|$ directly. To construct the Poisson equation for SMBH, we adopt a trilinear cloud‑in‑cell distribution $W(\mathbf{r})$ to spread SMBH mass onto the eight surrounding grid points, yielding an effective finite SMBH density ${M_{\rm BH}W\left(\mathbf{x}-\mathbf{x}_{\rm BH}(t+\Delta t)\right)}/{\Delta x^3}$. Usually $\mathbf{x}_{\rm BH}(t+\Delta t)$ is off‑grid during evolution, so $W\left(\mathbf{x}-\mathbf{x}_{\rm BH}(t+\Delta t)\right)$ dynamically spreads $M_{\rm BH}$ onto eight grid points accordingly with a dynamically varying density as ${M_{\rm BH}W\left(\mathbf{x}_i-\mathbf{x}_{\rm BH}(t+\Delta t)\right)}/{\Delta x^3}$. As a result, time-dependent gravitational multipoles are imposed on the spherical $\Phi_{\rm BH}(\mathbf{x},t+\Delta t)$. On the contrary, $\Phi_{\rm BH}(\mathbf{x}-\mathbf{x}_{\rm BH}(t+\Delta t),t+\Delta t)$ should be static and spherical for the BH-centered coordinate system. When SMBH initial position $\mathbf{x}_{\rm BH}(t_0)$ is set on‑grid with density $M_{\rm BH}/{\Delta x^3}$, there is no gravitational multipoles in the corresponding $\Phi_{\rm BH}(\mathbf{x}-\mathbf{x}_{\rm BH}(t_0),t_0)$, which is used to replace $\Phi_{\rm BH}(\mathbf{x}-\mathbf{x}_{\rm BH}(t+\Delta t),t+\Delta t)$ (or $\Phi_{\rm BH}(\mathbf{x},t+\Delta t)$) at each timestep in the SMBH-centered coordinate system.
Moreover, when $\mathbf{x}_{\rm BH}(t+\Delta t)$ is off‑grid, $\ddot{\mathbf{x}}_{\rm BH}$ (or $-\nabla\Phi_{\rm sol}\left(\mathbf{x}_{\rm BH}(t+\Delta t),t+\Delta t\right)$) is obtained by trilinear interpolation of on‑grid $-\nabla\Phi_{\rm sol}(\mathbf{x},t+\Delta t)$.

\begin{figure*}[]
\begin{center}
\subfloat{\includegraphics[width=0.75\textheight]{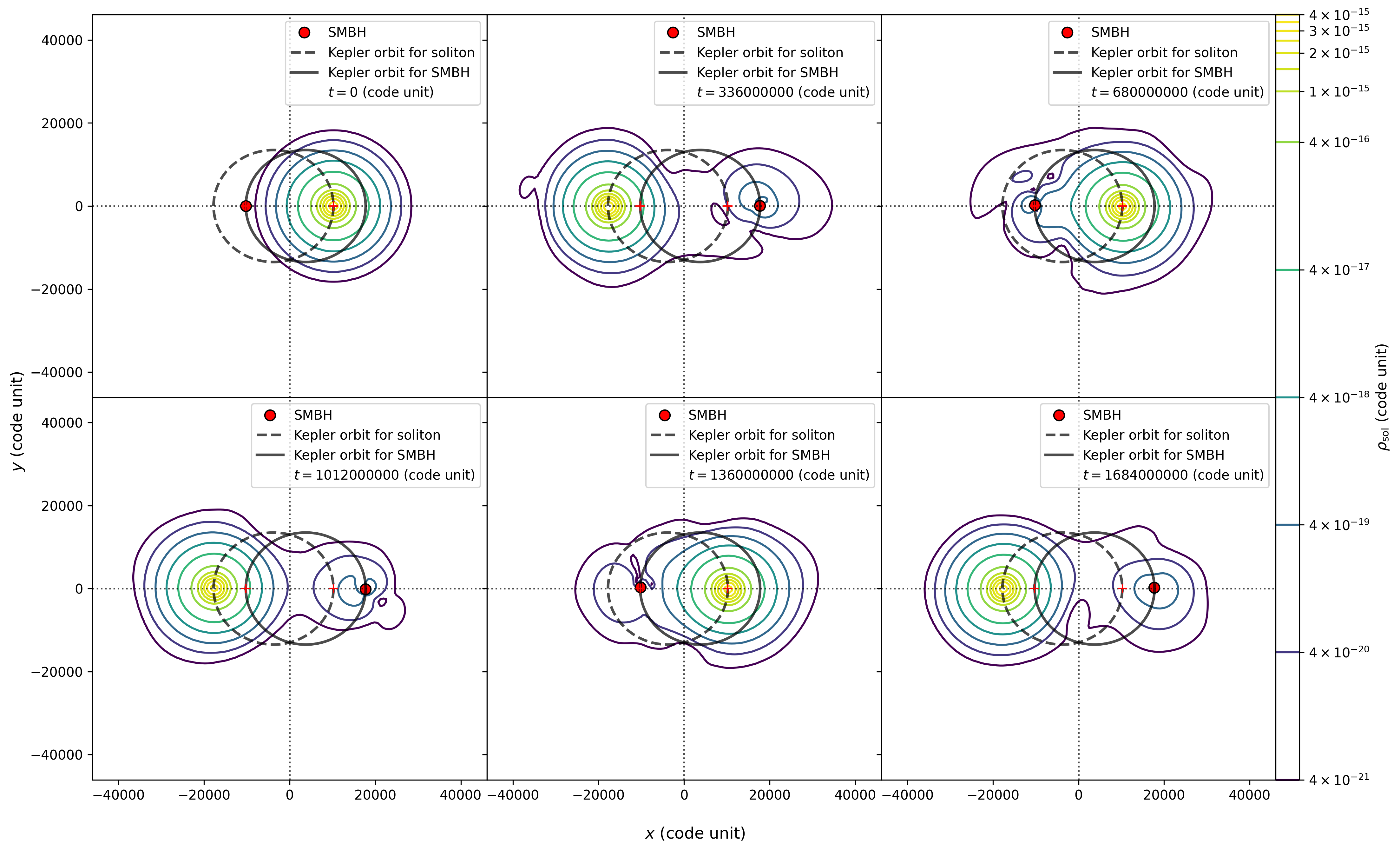}}
\end{center}
\captionsetup{justification=raggedright}
\caption{Snapshots of B1, where each density contour represents a line of constant $\rho_{\rm sol}$, its value is indicated by the side bars (for example, the peak density of initial configuration at $t=0$ is $\lambda^2\approx3.3\times10^{-15}$), the Keplerian orbits correspond to two equal-mass point masses, and two red ``$+$" symbols mark the initial positions.}
\label{fig:B1}
\end{figure*}

\begin{figure*}[]
\begin{center}
\subfloat{\includegraphics[width=0.75\textheight]{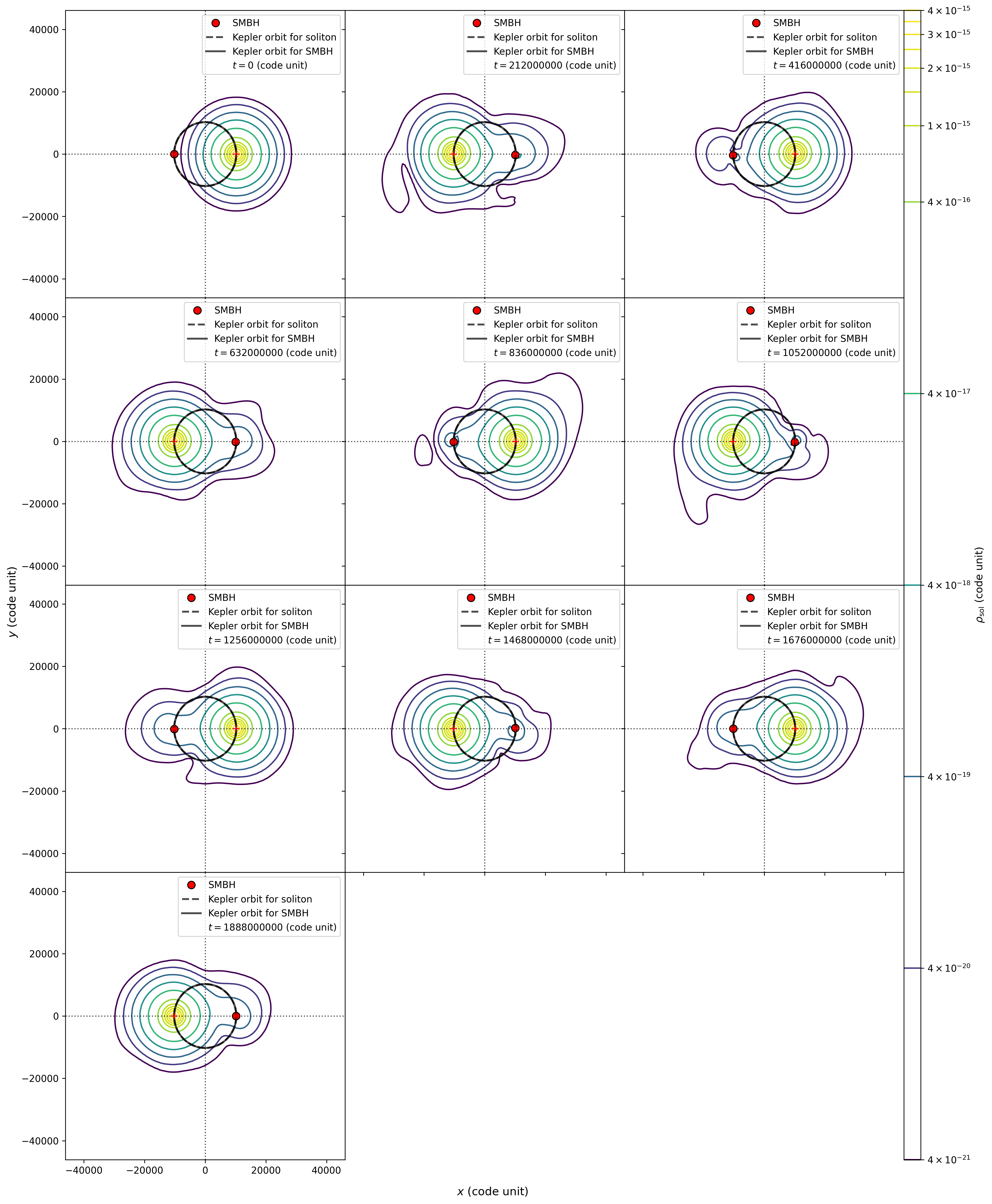}}
\end{center}
\captionsetup{justification=raggedright}
\caption{Same as Fig.~\ref{fig:B1} but for B2.} 
\label{fig:B2}
\end{figure*}

From $t_0=0$ to $t=2\times10^9$, as shown in Fig.~\ref{fig:B1}, there are two and a half complete orbital periods for B$1$, during which the SMBH only ``peels the $4\times10^{-19}$ onion" from the soliton whose initial peak density is $\lambda^2\approx3.3\times10^{-15}$. Since the soliton bulk remains intact, this equal-mass SMBH--FDM soliton binary with initial velocity of $\pm 0.00017$ behaves similarly to an equal-mass two-point-mass system and follows an outer elliptical Keplerian orbit with negligible deviation. Therefore, B1 can serve as a validation case for our simulations.
As shown in Fig.~\ref{fig:B2}, there are four and a half complete orbital periods for B$2$, during which the SMBH not only ``peels the $4\times10^{-19}$ onion" from the soliton but also tidally deforms its $4\times10^{-19}$ density layer. In general, the equal-mass SMBH--FDM soliton binary with initial velocity of $\pm 0.00015$ still follows a circular Keplerian orbit.
The story is different for B$3$. 
For example, at $t=332000000$, FDM on the SMBH-facing side is tidally stripped and settles around the SMBH, forming an accretion density layer of $4\times10^{-17}$. As a result, mass is redistributed in the binary. The center of mass shifts toward the SMBH side, now carrying the accretion layer, and the residual soliton recoils away from the SMBH. In other words, the SMBH spirals inward through implicit dynamical friction, while the remaining soliton re-adjusts its orbit under the new mass ratio. At the same time, FDM on the outer sides of both components is carried outward by centrifugal effects into tidal tails.
Regarding the final fate of B$3$ after $t=704000000$, we find that the binary settles into a central SMBH embedded within a soliton prototype, surrounded by a fully disrupted diffuse FDM halo. Evolving from this prototype into a stable soliton hosting the central SMBH requires additional FDM to be injected, which a closed and isolated simulation box cannot supply.

\begin{figure*}[]
\begin{center}
\includegraphics[width=0.35\textheight]{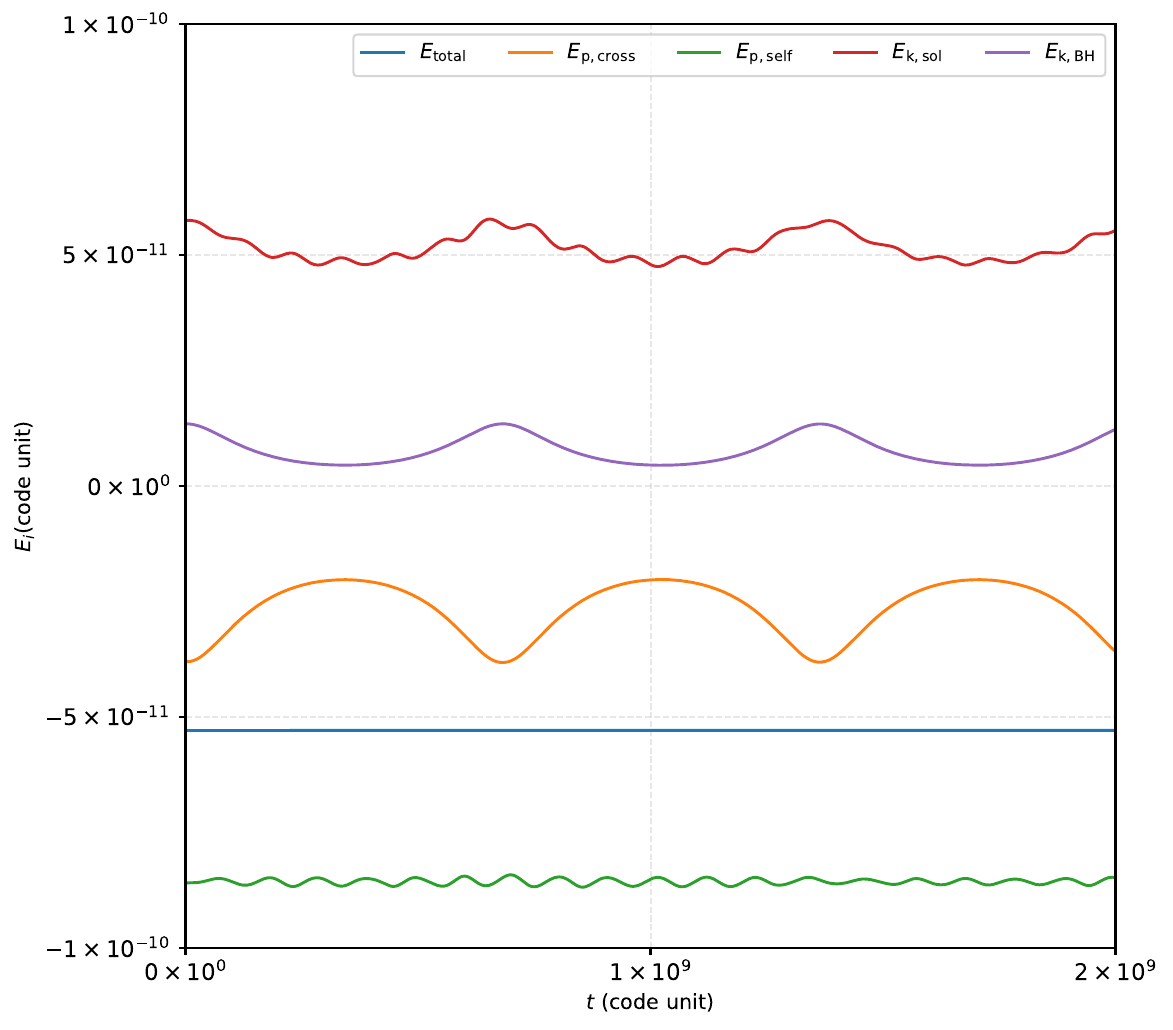}
\includegraphics[width=0.35\textheight]{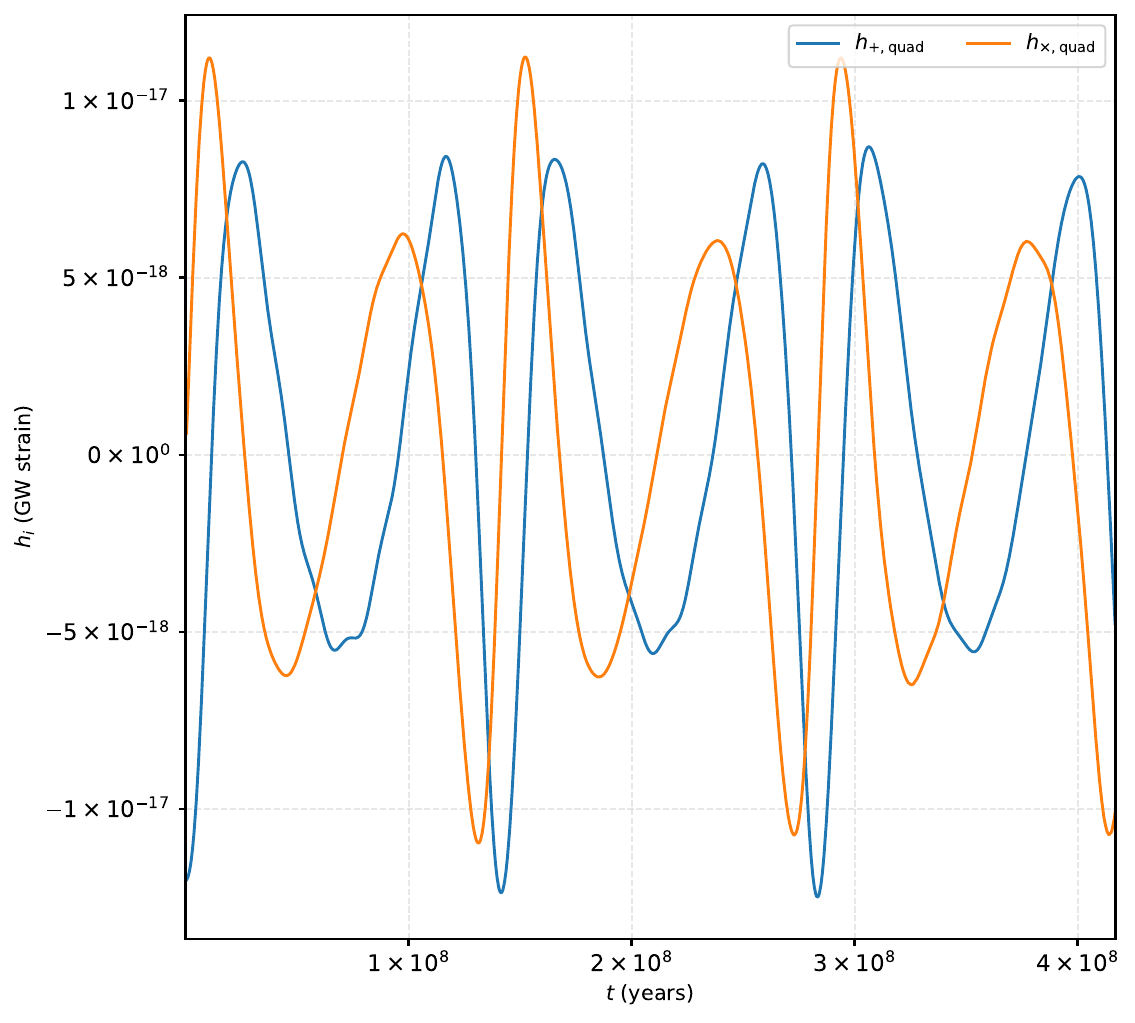}\\
\includegraphics[width=0.35\textheight]{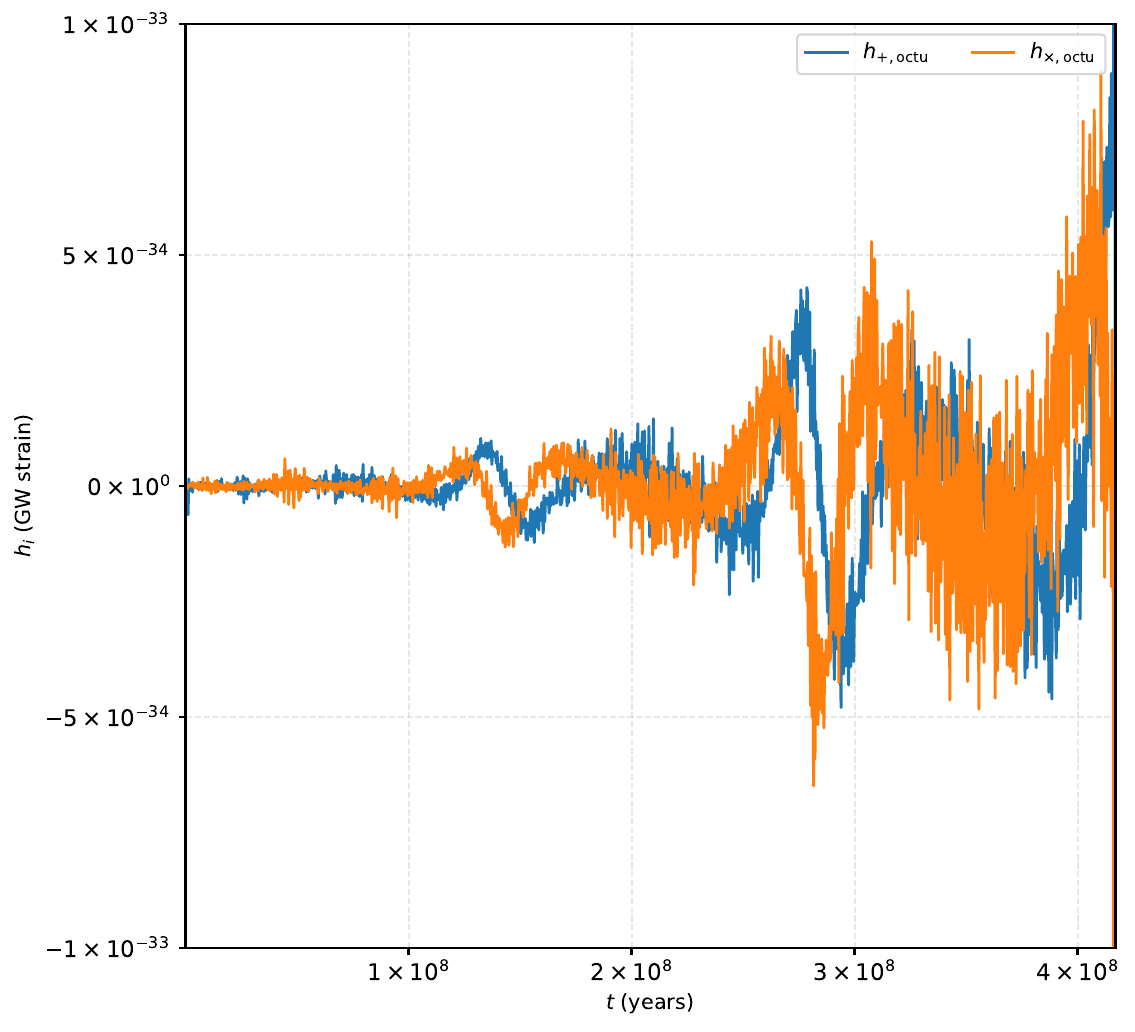}
\includegraphics[width=0.35\textheight]{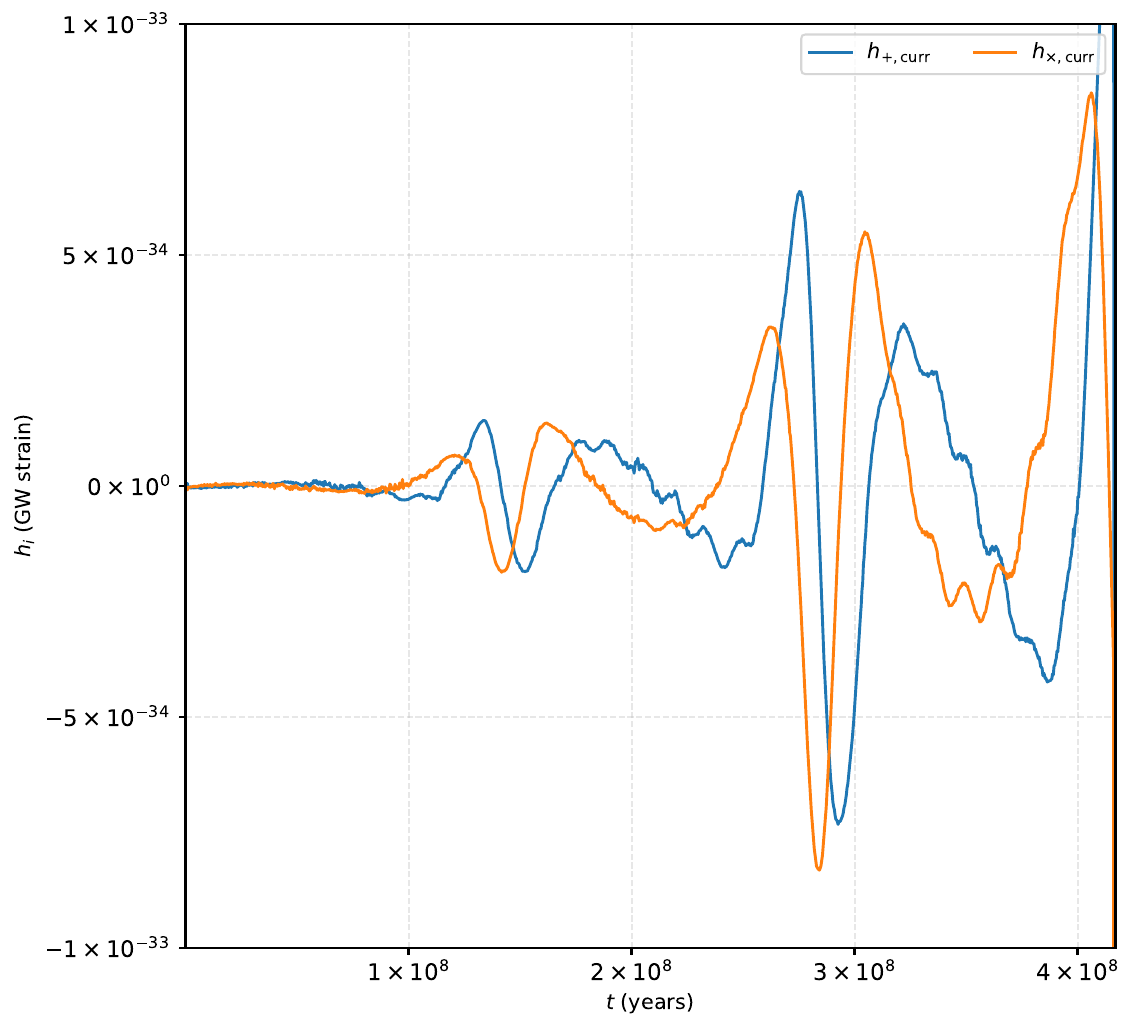}
\end{center}
\captionsetup{justification=raggedright}
\caption{Simulation of B1. The top-left panel presents the time evolution of individual energy components of the binary system, where energy conservation is maintained by an approximately constant $E_{\rm total}$ (blue line) with a fractional error $\Delta E_{\rm total}/E_{\rm total}\sim 10^{-4}$. The remaining panels show the GW strain evaluated at a luminosity distance of $1$Mpc, computed from the mass quadrupole moment (top right), the mass octupole moment (bottom left), and the current quadrupole moment (bottom right).}
\label{fig:gwB1}
\end{figure*}

\begin{figure*}[]
\begin{center}
\includegraphics[width=0.35\textheight]{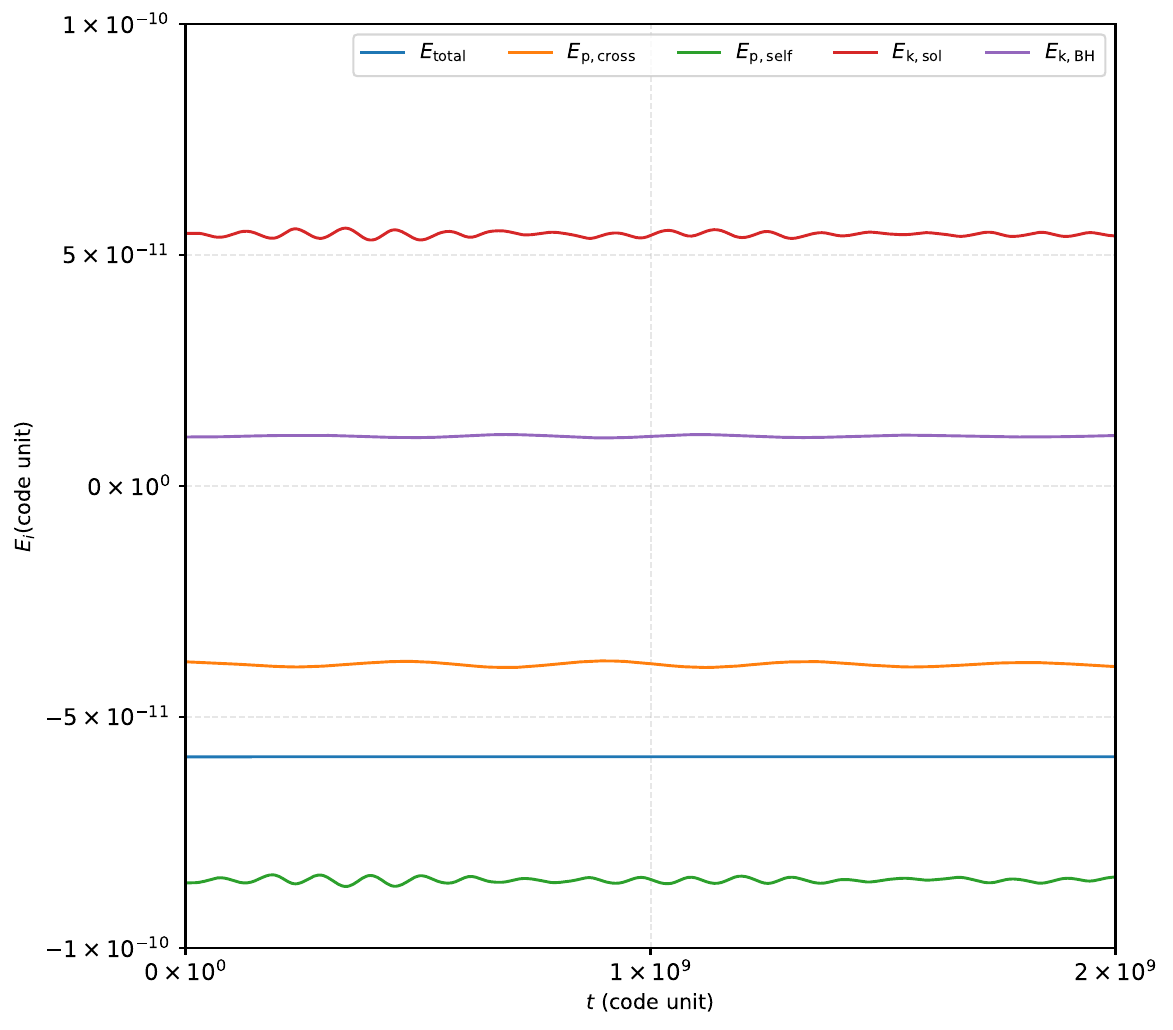}
\includegraphics[width=0.35\textheight]{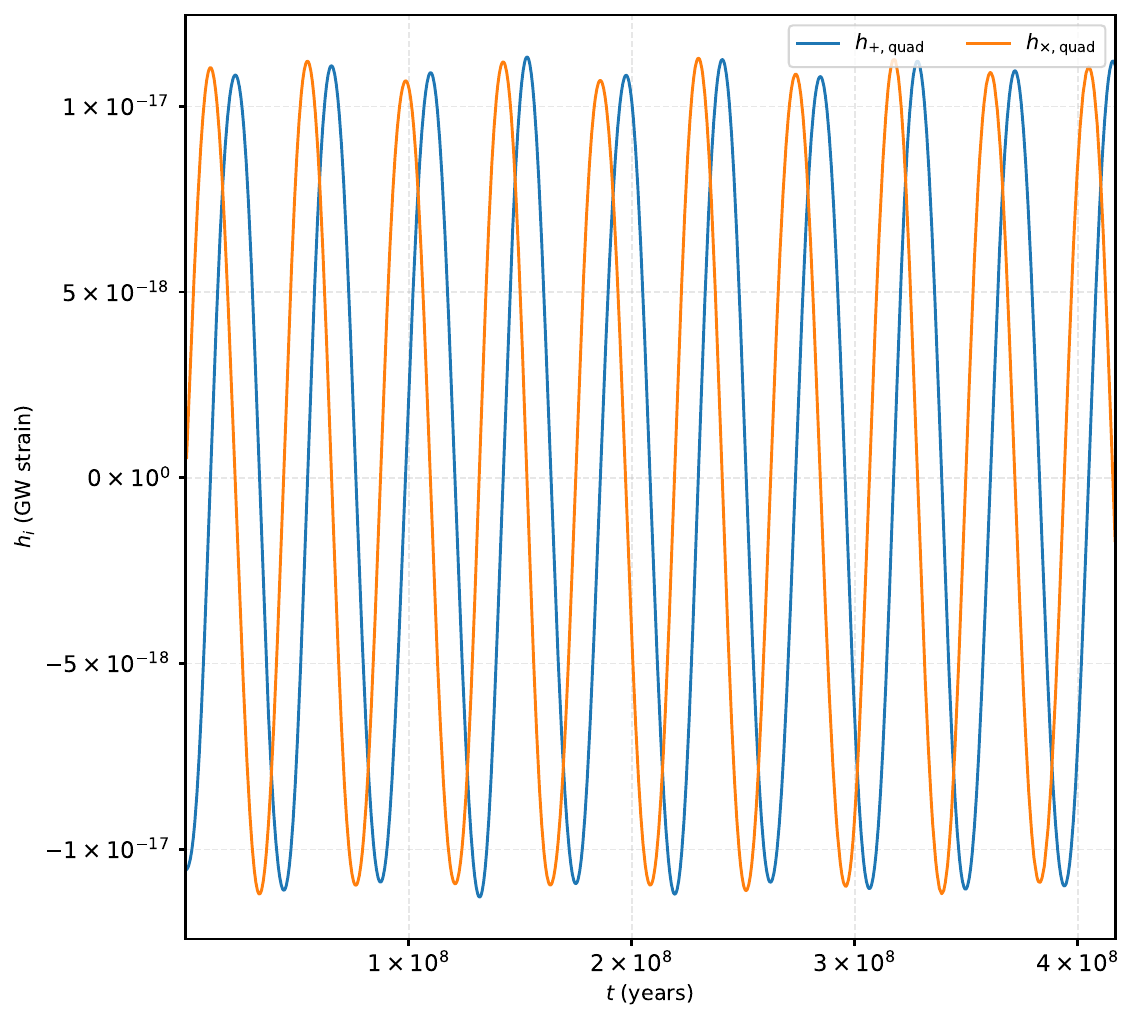}\\
\includegraphics[width=0.35\textheight]{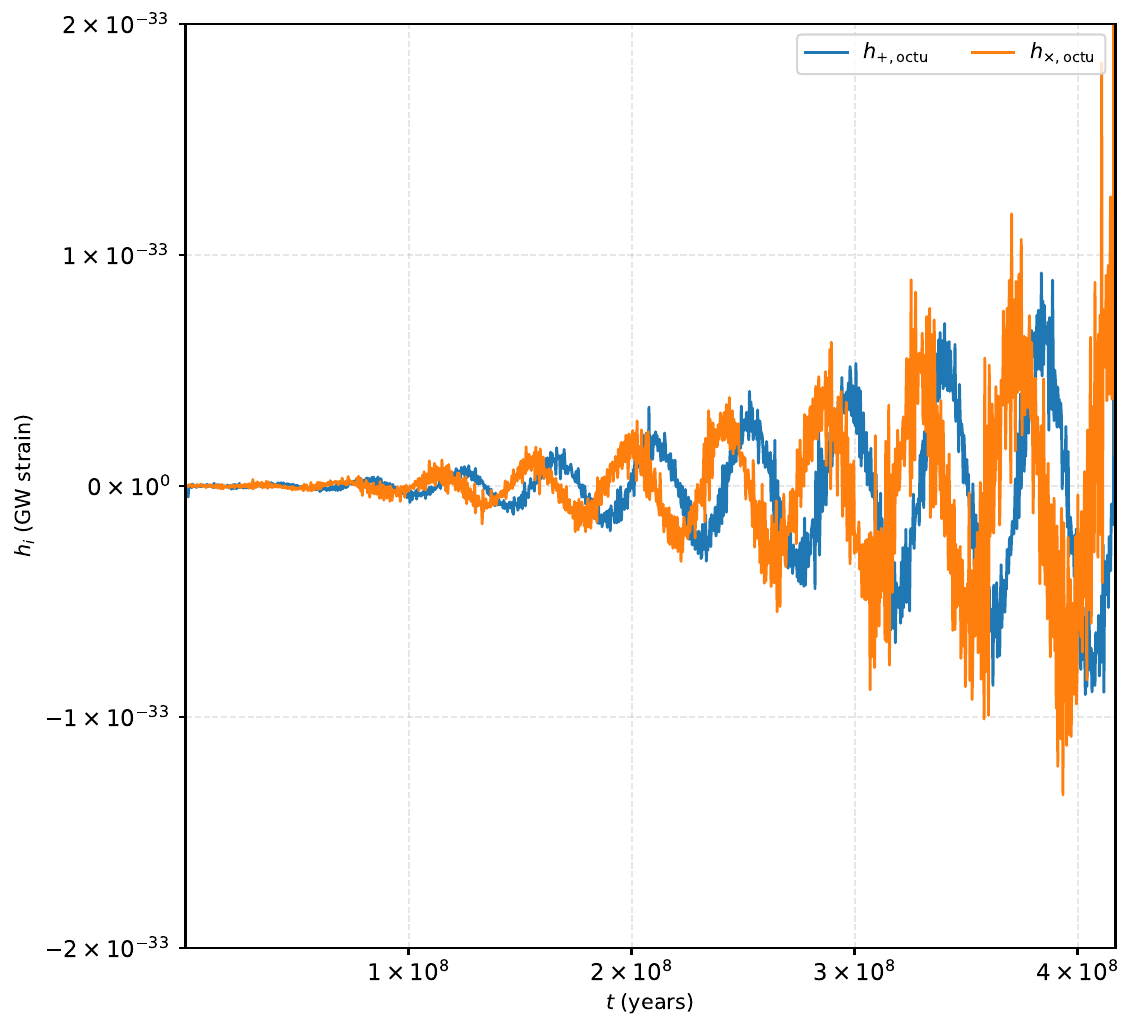}
\includegraphics[width=0.35\textheight]{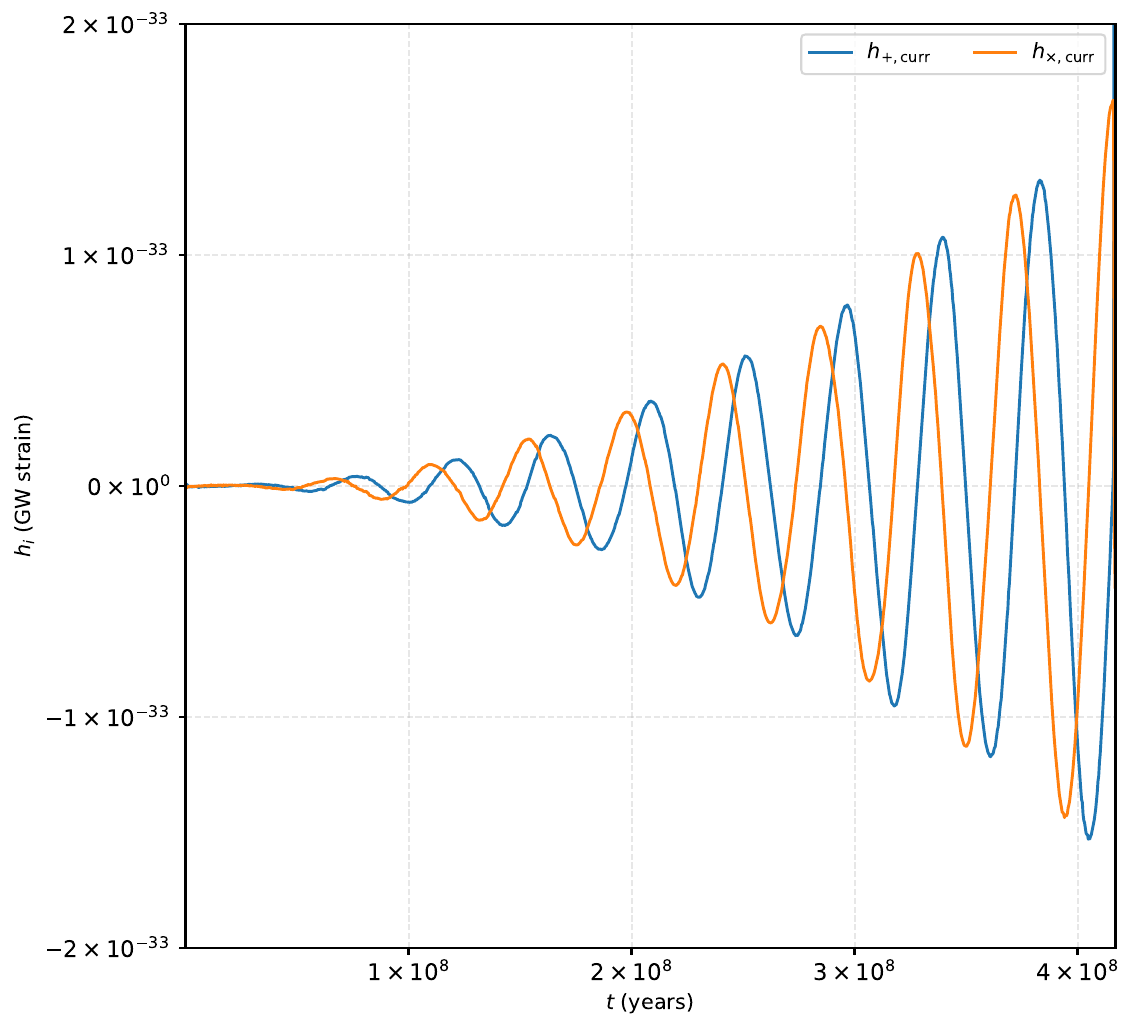}
\end{center}
\captionsetup{justification=raggedright}
\caption{Same as Fig.~\ref{fig:gwB1} but for B2.} 
\label{fig:gwB2}
\end{figure*}

\begin{figure*}[]
\begin{center}
\includegraphics[width=0.35\textheight]{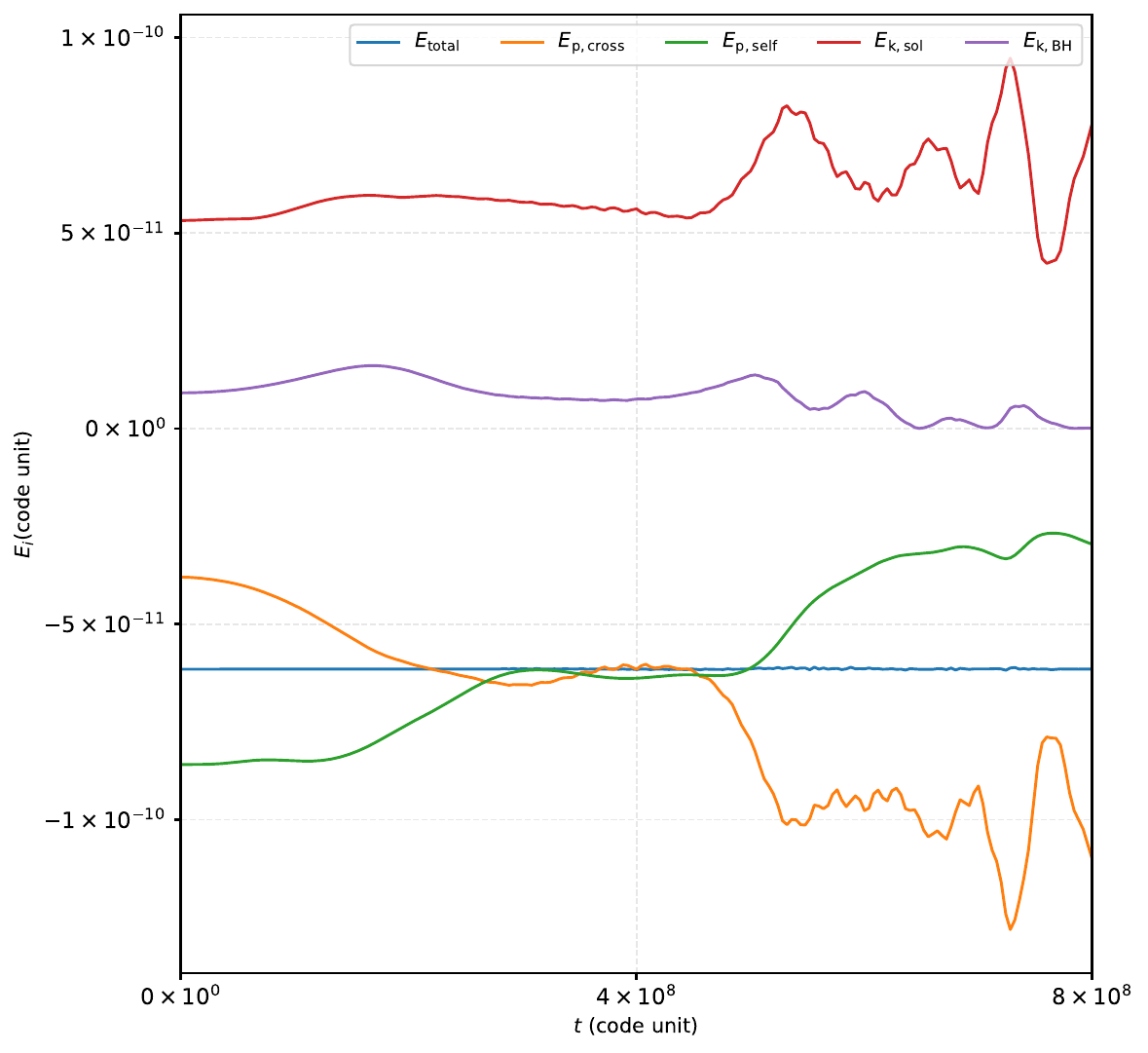}
\includegraphics[width=0.35\textheight]{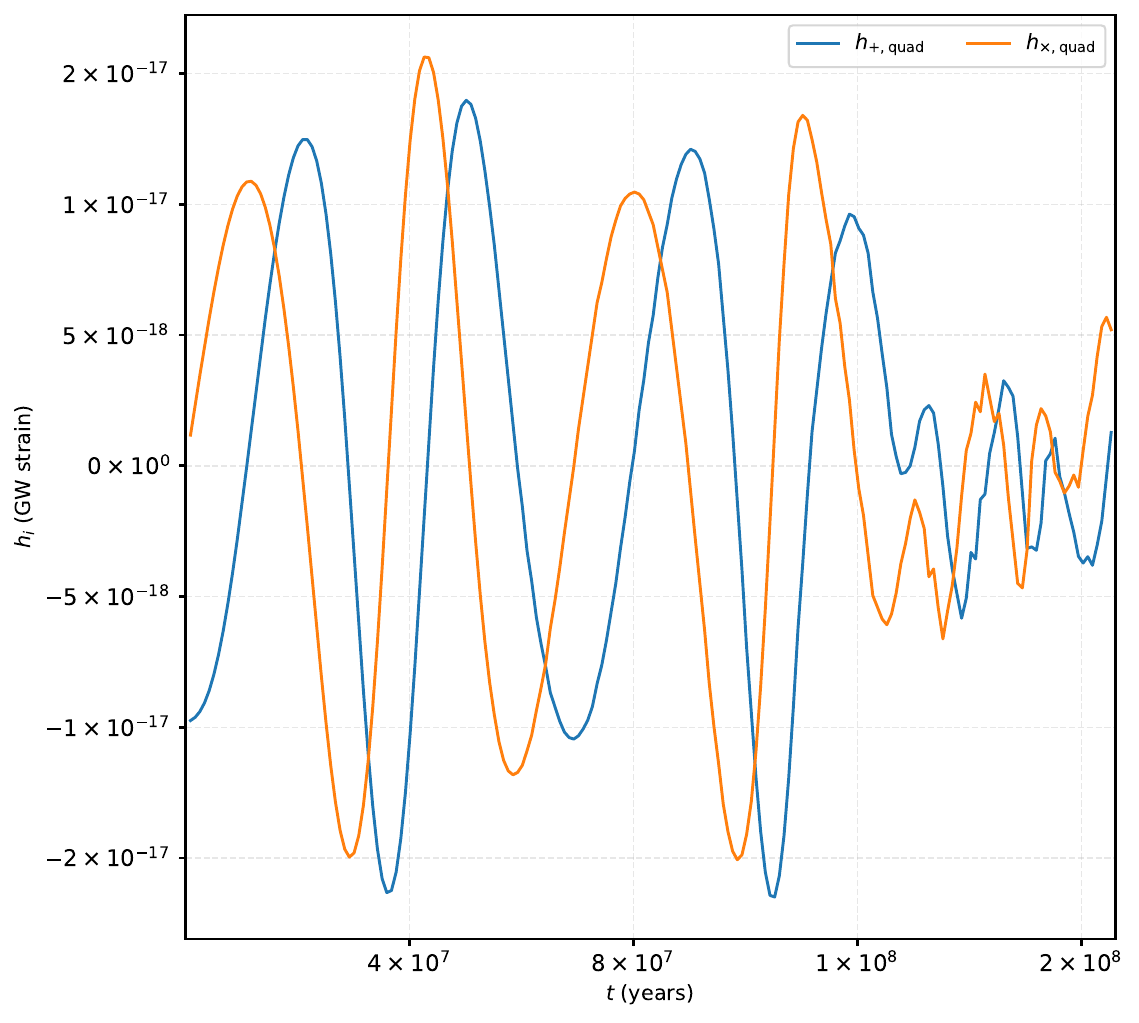}\\
\includegraphics[width=0.35\textheight]{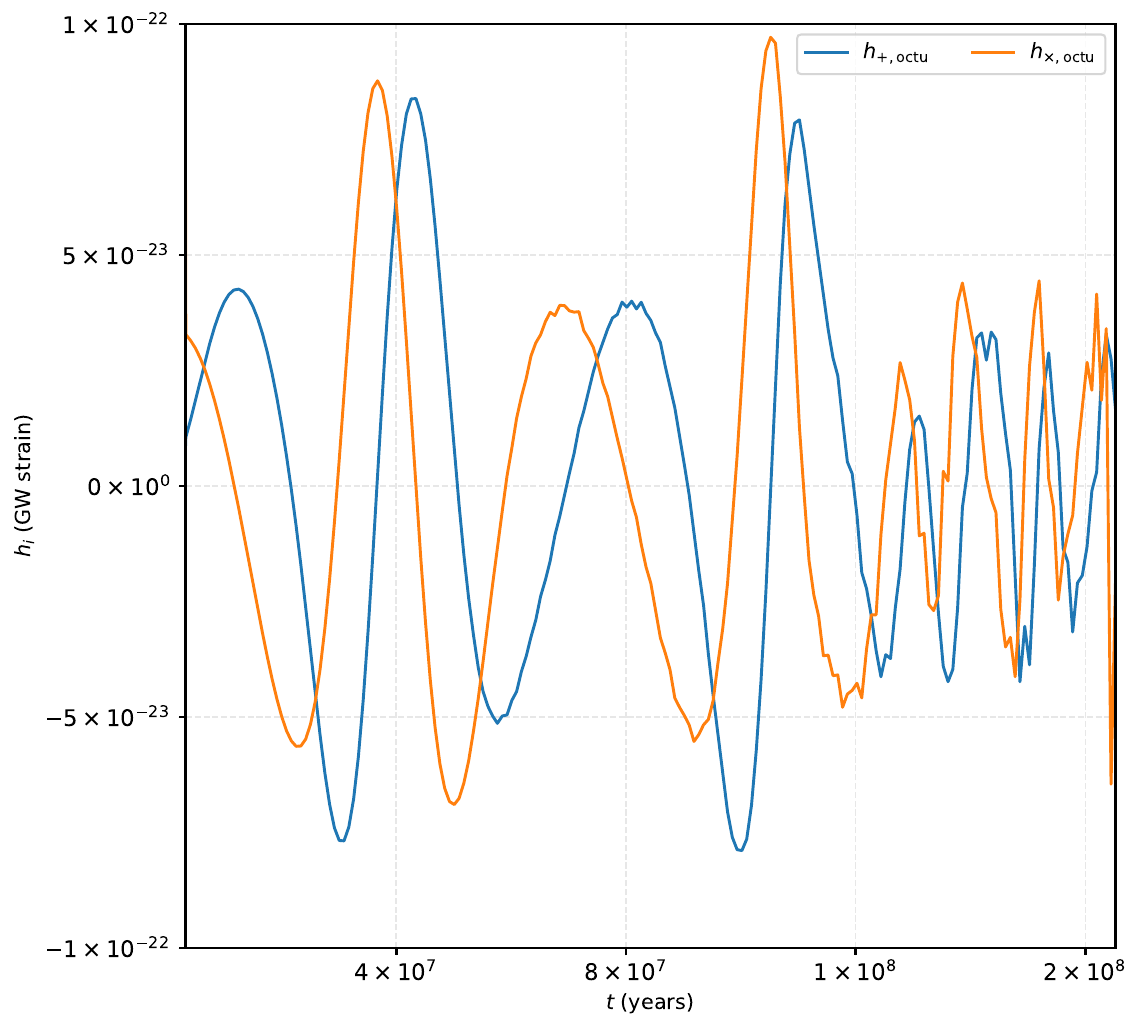}
\includegraphics[width=0.35\textheight]{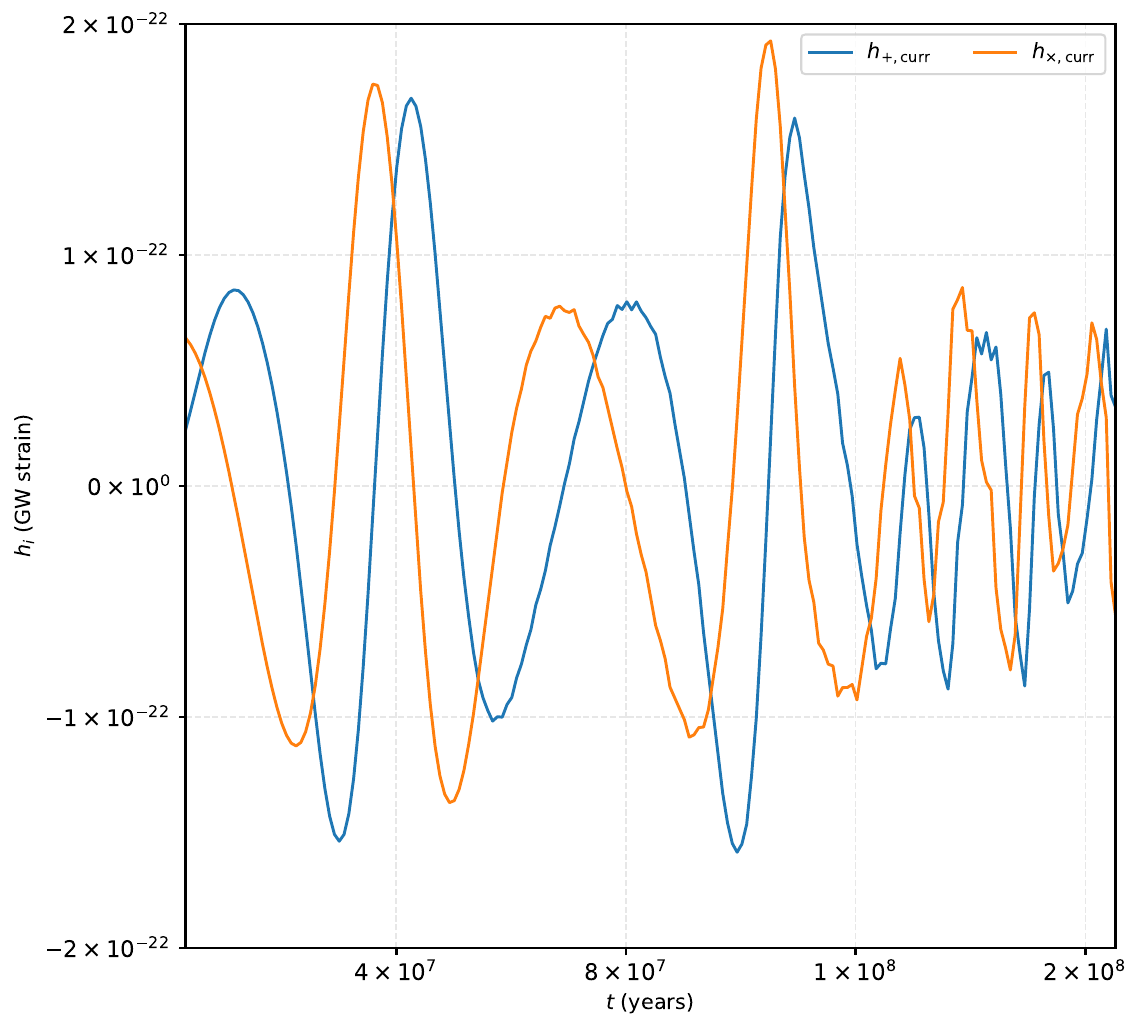}
\end{center}
\captionsetup{justification=raggedright}
\caption{Same as Fig.~\ref{fig:gwB1} but for B3.}
\label{fig:gwB3}
\end{figure*}

In the top-left panels of Fig.~\ref{fig:gwB1}, Fig.~\ref{fig:gwB2}, and Fig.~\ref{fig:gwB3}, we also show the time evolution of the individual energy components defined in Eq.~(\ref{eq:etot}).
We find that energy conservation is maintained by an approximately constant $E_{\rm total}$ (blue line) with a fractional error $\Delta E_{\rm total}/E_{\rm total}\sim 10^{-4}$ for B$1$, B$2$ and B$3$. The wiggles in $\tilde{E}_{\rm p,self}$ and $\tilde{E}_{\rm k,sol}$ across all runs illustrate the energy transfer within the soliton. In contrast, the dynamical fluctuations in $\tilde{E}_{\rm p,cross}$ and $\tilde{E}_{\rm k,BH}$ of B$2$ encode the differences between the equal-mass SMBH--FDM soliton binary and an equal-mass two-point-mass system.

\begin{figure*}[]
\begin{center}
\subfloat{\includegraphics[width=0.75\textheight]{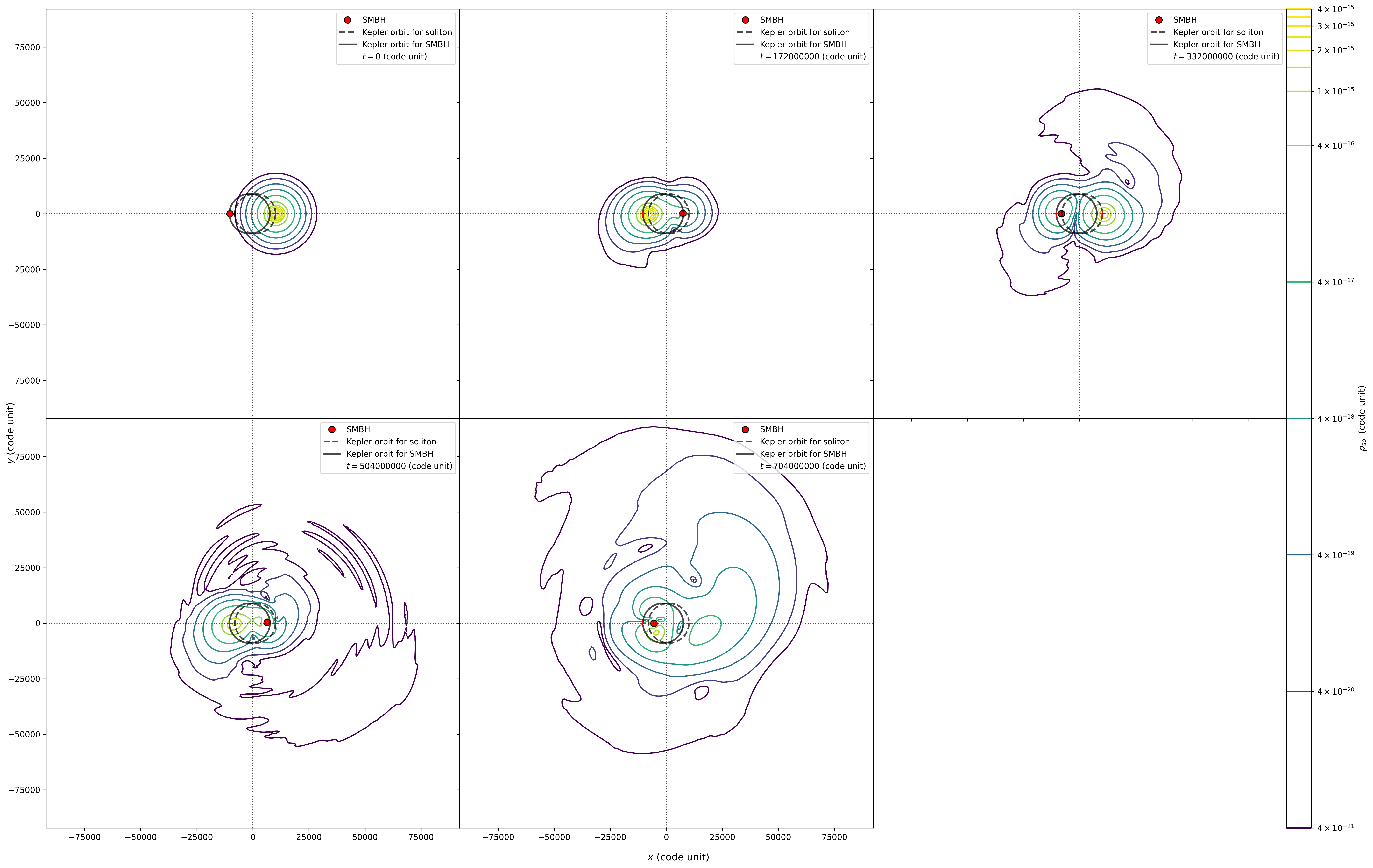}}
\end{center}
\captionsetup{justification=raggedright}
\caption{Same as Fig.~\ref{fig:B1} but for B3.}
\label{fig:B3}
\end{figure*}

\section{GWs from SMBH--FDM Soliton Binary}
\label{sec:gw}
As shown in Fig.~\ref{fig:B1}, Fig.~\ref{fig:B2} and Fig.~\ref{fig:B3}, regular or irregular orbital dynamics is accompanied by a time-dependent deformation of soliton. Therefore, during binary evolution, its total energy-momentum tensor, $T_{\mu\nu}$, evolves with time. Whether the emitted GWs carry away sufficient energy and momentum from the binary system such that the GW back-reaction should be considered by including the wave equation for GWs
\begin{equation}
\label{eq:wave}
\square h_{\mu\nu}=-\frac{16\pi G}{c^4} T_{\mu\nu},
\end{equation}
in a further extended SP system?
To address this question, under the assumption that the linearized theory is valid for a point-like SMBH and a diffuse FDM soliton, we compare the energy carried away by GWs over the entire simulation, $E_{\rm{\rm{GW}}}$, with the dynamical fluctuations (not numerical noise) of individual energy components of the binary over a single orbital period, $\Delta E_i$.

First, solving Eq.~(\ref{eq:wave}) in the transverse‑traceless (TT) gauge within the multipole expansion~\cite{Blanchet:1995fg,Roskill:2023bmd}, we obtain the GW tensor
\begin{align}
\nonumber
h_{ij}^{TT}(\mathbf{x},t)&=\frac{1}{r}\frac{2G}{c^4}\Lambda_{ij,kl}\ddot{\mathcal{Q}}^{kl}\\\nonumber
&\quad +\frac{1}{r}\frac{2G}{c^5}\Lambda_{ij,kl}\left[\frac{1}{3}n_{m}\dddot{\mathcal{O}}^{klm}+\frac{2}{3}n_{m}\ddot{\mathcal{Z}}^{klm}\right]\\
&\quad +...,
\end{align}
where $\Lambda_{ij,kl}$ is the TT projection operator orthogonal to the propagation unit vector $n^i$
\begin{align}\nonumber
\nonumber
\Lambda_{ij,kl}&=P_{ik}P_{jl}-\frac{1}{2}P_{ij}P_{kl},\\
P_{ij}&=\delta_{ij}-n_{i}n_{j},
\end{align}
$\mathcal{Q}^{ij}$ is the mass quadrupole moment
\begin{align}
\nonumber
\mathcal{Q}^{ij}&=I^{ij}-\frac{1}{3}\delta^{ij}I^{kk},\\
I^{ij}&=\frac{1}{c^2}\int T^{00}(\mathbf{x},t) x^{i}x^{j}\mathrm{d}x^3,
\end{align}
$\mathcal{O}^{ijk}$ is the mass octupole moment
\begin{align}
\nonumber
\mathcal{O}^{ijk}&=I^{ijk}-\frac{1}{5}\left[\delta^{ij}I^{llk}+\delta^{ik}I^{ljl}+\delta^{jk}I^{ill}\right],\\
I^{ijk}&=\frac{1}{c^2}\int T^{00}(\mathbf{x},t)x^{i}x^{j}x^{k}\mathrm{d}x^3,
\end{align}
and $\mathcal{Z}^{ijk}$ is the current quadrupole moment
\begin{align}
\nonumber
\mathcal{Z}^{ijk}&=I^{i,jk}+I^{j,ik}-2I^{k,ij},\\
I^{i,jk}&=\frac{1}{c}\int T^{0i}(\mathbf{x},t)x^{j}x^{k}\mathrm{d}x^3.
\end{align}
For the SMBH–FDM‑soliton binary, the mass octupole moment arises not only from the soliton deformation during the evolution, but also from the initial parity asymmetry originating from the distinct spatial profiles of the point‑like SMBH and a diffuse FDM soliton, even when they are of equal mass.

Then, using the energy-momentum tensor $T_{\mu\nu}$ obtained from our simulations, we explicitly compute the two GW polarizations for propagation along the $z$-direction, $n^{i}=(0,0,1)$,
\begin{align}
\nonumber
h_{+}&=h_{11}^{TT}(t-r_0/c),\\
h_{\times}&=h_{12}^{TT}(t-r_0/c),
\end{align}
where the source distance $r_0$ is taken to be $1$Mpc and the mass of FDM particle is $m=10^{-22}\rm{eV}/c^2$ in Fig.~\ref{fig:gwB1}, Fig.~\ref{fig:gwB2} and Fig.~\ref{fig:gwB3}. 
From these figures, we find that the GWs induced by $\mathcal{O}^{ijk}$ are comparable to those induced by $\mathcal{Z}^{ijk}$, but both are subdominant to the contributions from $\mathcal{Q}^{ij}$ and that the frequency of GWs is typically (few tens of Myr)$^{-1}$ for $m=10^{-22}\rm{eV}/c^2$.
To justify our neglect of the GW back-reaction on the evolution of FDM solitons during our simulations, we integrate the energy carried away by GWs over the entire simulation duration and compare the resulting $E_{\rm{\rm{GW}}}$ with the dynamical fluctuations
(not numerical noise) of $E_{\rm{p,self}}$ within one orbital period. We find that the former is given by
\begin{equation}
E_{\rm{\rm{GW}}}=\frac{c^3r_0^2}{32\pi G}\int d\Omega\int dt\frac{\partial h^{TT}_{ij}}{\partial t}\frac{\partial h_{TT}^{ij}}{\partial t},
\end{equation}
which is much smaller than the latter, such as $E_{\rm{\rm{GW}}}/\Delta E_{\rm{p,self}}\sim10^{-16}$ for B$1$, $E_{\rm{\rm{GW}}}/\Delta E_{\rm{p,self}}\sim10^{-15}$ for B$2$ and $E_{\rm{\rm{GW}}}/\Delta E_{\rm{p,self}}\sim10^{-15}$ for B$3$. Therefore, our approximation of neglecting GW back-reaction is reasonable.

\section{Summary and Discussion}
\label{sec:sd}
In this paper, we do not confine ourselves to the two extreme limits where FDM soliton serves as an FDM background for SMBH~\cite{Wang:2021udl,Zhang:2026mse,Boey:2025qbo} or SMBH supplies an external gravitational potential for FDM soliton~\cite{Davies:2019wgi}, but consider the intermediate regime where SMBH and FDM soliton have comparable masses and form a SMBH--FDM soliton binary. To simulate the evolution of such a binary, we modified $\mathtt{PyUltraLight}$~\cite{Edwards:2018ccc} to evolve the SMBH trajectory with the velocity-Verlet scheme besides its original split-step Fourier method for the soliton evolution. We find that B$1$, on an outer elliptical orbit, and B$2$, on a circular orbit, both behave like an equal-mass point-mass binary. For B$3$, however, the SMBH initially peels the FDM soliton layer by layer—an ``onion-peeling" stage—and eventually disrupts it. We also compute GWs from B$1$, B$2$, and B$3$, and demonstrate that the GW back-reaction on our extended SP system is negligible.

When the mass ratio between SMBH and FDM soliton is small, $M_{\rm BH}/M_{\rm sol}\lesssim10\%$, the staggered leapfrog algorithm is used to evolve SMBH within an FDM background~\cite{Wang:2021udl,Zhang:2026mse}. However, when the mass ratio becomes large enough that SMBH and FDM soliton form a gravitationally bound binary, we find that the staggered-Leapfrog algorithm performs poorly for SMBH orbital evolution in such a binary. Therefore, in this paper, we turn to a synchronized leapfrog algorithm~\cite{Figueroa:2020rrl}, namely the velocity-Verlet algorithm.
In fact, we also tested another synchronized leapfrog algorithm, the position-Verlet algorithm, and find that it is also not suitable for evolving SMBH in our cases. 

The frequencies of GWs computed in this paper are very low and comparable to the low frequency limit of the primordial GWs ($\gtrsim10^{-16}$Hz ) arising from primordial tensor fluctuations during cosmic inflation. Whereas the primordial GWs are expected to be detected by the B-mode polarization anisotropies of the cosmic microwave background (CMB)~\cite{BICEP:2021xfz,Li:2017drr}, GWs at $10^{-8}-10^{-3}$Hz from SMBH binaries in galactic nuclei overlap the frequency band of pulsar timing arrays (PTA)~\cite{NANOGrav:2023gor,EPTA:2023fyk,Reardon:2023gzh}, GWs in the range of $10^{-3}-10^{3}$Hz from compact binaries in galaxies would be detected by future space-based interferometers~\cite{LISA:2017pwj,Hu:2017mde,TianQin:2015yph} at the low-frequency end and have already been detected by ground-based interferometers~\cite{KAGRA:2021vkt,LIGOScientific:2020ibl,LIGOScientific:2018mvr} at the high-frequency end, GWs at frequencies higher than $10$kHz induced by such as preheating after inflation~\cite{Khlebnikov:1997di,Easther:2006gt,Garcia-Bellido:2007fiu} or phase transitions in the early Universe~\cite{Grojean:2006bp,Hindmarsh:2015qta,Hindmarsh:2013xza,Kosowsky:1992rz} can trigger responses only in certain novel laboratory detectors~\cite{Aggarwal:2020olq}, unfortunately there is no readily available detection program designed for GWs with frequencies of order (few tens of Myr)$^{-1}$.

\begin{acknowledgments}
We acknowledge the use of HPC Cluster of Tianhe II in National Supercomputing Center in Guangzhou. 
\end{acknowledgments}

\end{document}